\documentclass[aip,pof,preprint,groupedaddress]{revtex4-2}  %

\usepackage{graphicx}
\usepackage{amsmath, amssymb, amsfonts}
\usepackage{physics}
\usepackage[export]{adjustbox}  %

\makeatletter
\newcommand{\myfontsize}{\f@size pt}
\makeatother

\newcommand{\Relam}{\mathrm{Re}_{\lambda}}
\newcommand{\De}{\mathrm{De}}

\newcommand{\tauL}{\tau_{\mathrm{L}}}  %
\newcommand{\taup}{\tau_{\mathrm{p}}}  %
\newcommand{\Pin}{P_{\mathrm{in}}}

\newcommand{\HL}{\color{magenta}}
\usepackage{marginnote}
\usepackage[
    backgroundcolor=blue!15,
    bordercolor=blue,
    linecolor=blue,
    textsize=tiny,
]{todonotes}
\usepackage{changepage} %
\strictpagecheck        %
\newcommand{\markerR}[2]{%
    \begingroup%
    \checkoddpage%
    \setlength{\marginparwidth}{14mm}%
    \setlength{\marginparsep}{2mm}%
    \let\marginpar\marginnote%
    \ifoddpage%
        \normalmarginpar\todo[size=\tiny]{#1}%
    \else%
        \reversemarginpar\todo[size=\tiny]{#1}%
    \fi%
    \endgroup%
    {\HL #2}%
}
\strictpagecheck        %
\newcommand{\markerL}[2]{%
    \begingroup%
    \checkoddpage%
    \setlength{\marginparwidth}{14mm}%
    \setlength{\marginparsep}{7mm}%
    \let\marginpar\marginnote%
    \ifoddpage%
        \reversemarginpar\todo[%
            size=\tiny,%
        ]{#1}%
    \else%
        \normalmarginpar\todo[%
            size=\tiny,%
        ]{#1}%
    \fi%
    \endgroup%
    {\HL #2}%
}

\makeatletter
\let\orig@makecaption\@makecaption
\long\def\@makecaption#1#2{\begingroup\linespread{1}\selectfont\orig@makecaption{#1}{#2}\endgroup}
\makeatother

\begin{document}

\ifdefined\linenumberfont\renewcommand{\linenumberfont}{\normalfont\footnotesize\color{gray}}\fi %

\title{Scale-to-scale alignment of vorticity and strain rate in turbulence of dilute polymer solutions at high Deborah number}

\author{Hayato Masuda}
\email{h\_masuda@fm.me.es.osaka-u.ac.jp}
\author{Yusuke Koide}
\author{Yutaro Motoori}
\author{Susumu Goto}
\affiliation{Graduate School of Engineering Science, The University of Osaka, Toyonaka, Osaka, 560-8531, Japan}

\begin{abstract}
    A widely accepted picture of the energy cascade in Newtonian turbulence involves vortices successively stretching smaller, next-generation vortices.
    To elucidate how a small amount of polymer modulates this process, we conduct direct numerical simulations of turbulence in polymer solutions with a relaxation time much longer than the largest-eddy turnover time.
    We visualize scale-decomposed vortices and examine the alignment between vorticity and strain rate across scales.
    Although the forcing-scale strain rate still stretches next-generation vortices, stretching between generations is significantly suppressed at smaller scales, where the flow becomes quasi-two-dimensional.
    This suggests that polymers modify the vortex-stretching picture of the energy cascade.
\end{abstract}

\maketitle

\textit{Background and purpose}---In turbulence of a Newtonian fluid, energy cascades from large to small scales, and coherent vortices of various sizes are generated and sustained in this process \cite{Richardson_1922,Kolmogorov_1941,Tennekes_and_Lumley_1972,Frisch_1995,Alexakis_and_Biferale_2018,Motoori_and_Goto_2019,Fujino_et_al_2023,Goto_and_Motoori_2024}.
Although there are various physical pictures of the energy cascade \cite{Carbone_and_Bragg_2020,Johnson_2020,Johnson_2021}, we focus on the picture based on vortex stretching \cite{Taylor_1938,Goto_2008,Goto_et_al_2017}.
In this picture, large-scale vortices driven by an external force stretch and intensify smaller-scale vortices, generating coherent vortices of the next generation.
Similarly, the generated coherent vortices stretch even smaller-scale vortices to generate those of the subsequent generation.

Previous studies have suggested that polymer addition weakens the energy cascade \cite{de_Angelis_et_al_2005,Liberzon_et_al_2006,Casciola_and_De_Angelis_2007,Ouellette_et_al_2009,Cai_et_al_2010,Perlekar_et_al_2010,de_Angelis_et_al_2013,Xi_et_al_2013,Valente_et_al_2014,Valente_et_al_2016,Nguyen_et_al_2016,Zhang_et_al_2021,Zhang_and_Xi_2022,Rehman_et_al_2022,Rosti_et_al_2023,Singh_and_Rosti_2025,Wang_et_al_2025,Chiarini_et_al_2025_JFM,Chiarini_et_al_2026,Zhang_et_al_2026}.
These studies quantitatively investigated changes in the cascade through the energy spectrum, the scale-by-scale energy transfer, and the statistics of the velocity gradient.
However, it has not been directly clarified how polymers modulate the vortex stretching between generations, which is responsible for the energy cascade.
To capture the interactions across scales in turbulence, scale decomposition of the velocity field is essential \cite{Goto_2008,Leung_et_al_2012,Goto_et_al_2017,Doan_et_al_2018,Motoori_and_Goto_2019,Motoori_and_Goto_2021,Fujino_et_al_2023}.
In the present study, we therefore apply scale decomposition to the velocity field of turbulence in dilute polymer solutions and aim to elucidate how polymers change the vortex-stretching process, based on statistics in physical space.

To this end, we conduct direct numerical simulations of turbulence coupled with Brownian dynamics simulations of finitely extensible nonlinear elastic (FENE) dumbbells, where turbulence and polymers interact with each other \cite{Watanabe_and_Gotoh_2013,Masuda_et_al_2026_arXiv}.
To examine the vortex stretching between generations, we consider turbulence at a Reynolds number at which several generations of coherent vortices are observed in the Newtonian case.
To this turbulence, we add polymers with a relaxation time $\tau_{\mathrm{p}}$ much longer than the turnover time of the largest eddies (i.e., the integral time $\tau_{\mathrm{L}}$).
Such polymers can interact with vortices at all scales in turbulence and are therefore suitable for investigating the modulation of the energy cascade over a wide range of scales.
In the following, by visualizing vortical structures and evaluating the statistics of vorticity and strain rate, we demonstrate that, for turbulence in dilute polymer solutions, vortex stretching between adjacent generations is suppressed at scales smaller than the forcing scale and that the flow at these scales becomes quasi-two-dimensional.

\textit{Numerical methods}---The details are described in Refs.~\onlinecite{Watanabe_and_Gotoh_2013, Masuda_et_al_2026_arXiv}, and we provide an overview here.
The fluid velocity field $\vb*{u}(\vb*{x}, t)$ obeys the continuity equation
\begin{gather}
    \div{\vb*{u}} = 0 \label{eq:mass_consv}
\end{gather}
and the Navier--Stokes equation
\begin{gather}
    \pdv{\vb*{u}}{t} + \vb*{u} \cdot \grad{\vb*{u}} = - \frac{1}{\rho} \grad{p} + \nu_{\mathrm{f}} \nabla^2{\vb*{u}} + \vb*{f}_{\mathrm{ex}} + \vb*{f}_{\mathrm{p}}, \label{eq:NS_eq}
\end{gather}
where $p(\vb*{x}, t)$ is the pressure, $\rho$ is the density of the solution, $\nu_{\mathrm{f}}$ is the kinematic viscosity of the solvent, $\vb*{f}_{\mathrm{ex}}(\vb*{x}, t)$ is the external force, and $\vb*{f}_{\mathrm{p}}(\vb*{x}, t)$ is the feedback force exerted by the polymers on the fluid, which is evaluated from the polymer elastic stress.
We numerically solve Eqs.~\eqref{eq:mass_consv} and \eqref{eq:NS_eq} using the finite difference method.
We model a polymer as a FENE dumbbell, which consists of two beads connected by a nonlinear spring.
The center-of-mass position vector $\vb*{r}_{\mathrm{g}}(t)$ and the end-to-end vector $\vb*{R}(t)$ of the dumbbell obey the overdamped Langevin equations
\begin{gather}
    \dv{\vb*{r}_{\mathrm{g}}}{t} = \vb*{u}(\vb*{r}_{\mathrm{g}}, t) + \vb*{W}_{\vb*{r}_{\mathrm{g}}} \label{eq:langevin_rg} 
\end{gather}
and 
\begin{gather}
    \dv{\vb*{R}}{t} = \grad{\vb*{u}}(\vb*{r}_{\mathrm{g}}, t)\cdot \vb*{R} - \frac{1}{2\taup}\frac{\vb*{R}}{1 - \abs{\vb*{R}}^2 / R_{\mathrm{max}}^2} + \vb*{W}_{\vb*{R}}, \label{eq:langevin_R}
\end{gather}
respectively.
Here, $R_{\mathrm{max}}$ is the maximum length of the dumbbell.
The terms $\vb*{W}_{\vb*{r}_{\mathrm{g}}}(t)$ and $\vb*{W}_{\vb*{R}}(t)$ represent the velocities due to thermal fluctuations.
We numerically integrate Eqs.~\eqref{eq:langevin_rg} and \eqref{eq:langevin_R} in time, using the explicit Euler method and the semi-implicit method \cite{Ottinger_1996}, respectively.

We compare two cases: Newtonian turbulence and turbulence significantly modulated in a dilute solution of polymers with a relaxation time much longer than the integral time $\tau_{\mathrm{L}}$ of the Newtonian turbulence.
The computational domain is a cube with side length $2\pi$ under periodic boundary conditions, and the number of grid points is $N_{\mathrm{grid}} = 512^3$.
We apply the external force in the wave-number range $0 < \abs{\vb*{k}} \leq \sqrt{2}$ so that the energy injection rate $\Pin$ is constant \cite{Lamorgese_and_Caughey_and_Pope_2004,Masuda_et_al_2026_arXiv}.
The Taylor microscale Reynolds number of the Newtonian turbulence is $\Relam \approx 150$.
For the polymer solution, we add $N_{\mathrm{p}}\:( = 10N_{\mathrm{grid}})$ dumbbells to this Newtonian turbulence at $t = 0$.
We set the Deborah number $\De = \taup / \tauL \approx 55$, the maximum length $R_{\mathrm{max}} = 100R_{\mathrm{eq}}$, and the polymer kinematic viscosity $\nu_{\mathrm{p}} = 0.1\nu_{\mathrm{f}}$.
Here, $R_{\mathrm{eq}}$ is the equilibrium length of the dumbbells.
The statistics shown below are time averages in the statistically steady state for both cases.

\begin{figure}
    \begin{center}
        \includegraphics[width=0.545\linewidth]{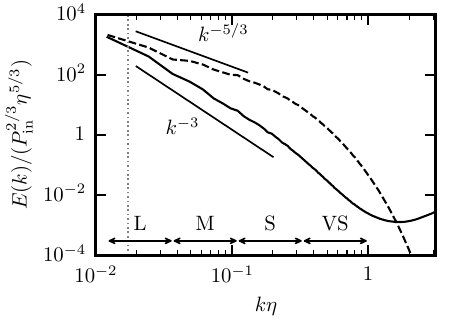}
        \caption{
            Turbulent energy spectra $E(k)$ for the Newtonian fluid (dashed line) and the polymer solution (solid line).
            The spectra are normalized by the energy injection rate $\Pin$ and the Kolmogorov length $\eta$ of the Newtonian fluid.
            The vertical dotted line indicates the maximum forcing wave number $k = \sqrt{2}$.
            The double-headed arrows indicate the wave-number ranges of the four decomposed scales: large ($\mathrm{L}$), medium ($\mathrm{M}$), small ($\mathrm{S}$), and very small ($\mathrm{VS}$).
        }
        \label{fig:energy_spectrum}
    \end{center}
\end{figure}

\textit{Modulation of energy spectrum}---Figure~\ref{fig:energy_spectrum} shows the turbulent energy spectra for the Newtonian fluid (dashed line) and the polymer solution (solid line).
The spectrum for the Newtonian fluid follows the $-5/3$ power law of the wave number $k$ for $k\eta \lesssim 10^{-1}$.
This indicates that in this wave-number range, the energy cascade occurs due to the nonlinearity of the Navier--Stokes equation.
In contrast, for the polymer solution, the energy spectrum is attenuated over a wide range of wave numbers up to $k\eta \approx 1$.
It is also seen that the spectrum is close to the $-3$ power law of $k$ for $0.02 \lesssim k\eta \lesssim 0.2$.
Thus, under these conditions, polymers modulate the energy cascade at all scales smaller than the forcing scale.
However, these energy spectra alone do not reveal how polymers change the vortex stretching between generations, which may underlie the modulation of the energy cascade.

\textit{Modulation of vorticity--strain alignment}---We therefore apply scale decomposition to the velocity field.
This allows us to evaluate vorticity and strain rate separately at each scale.
We can thus directly examine, in physical space, the vortex stretching between generations, which is responsible for the energy cascade.
Specifically, we use a band-pass filter that passes only the Fourier components of the velocity in a given wave-number range.
We thereby obtain the flow at the large ($1 \leq \abs{\vb*{k}} < 3$), medium ($3 \leq \abs{\vb*{k}} < 9$), small ($9 \leq \abs{\vb*{k}} < 27$), and very small ($27 \leq \abs{\vb*{k}} < 81$) scales.
All quantities discussed below, such as the vorticity and strain rate, correspond to one of these four scales.
The superscripts $\mathrm{L}$, $\mathrm{M}$, $\mathrm{S}$, and $\mathrm{VS}$ denote the large, medium, small, and very small scales, respectively (see Fig.~\ref{fig:energy_spectrum} for the corresponding wave-number ranges).

Vortex stretching is quantified by $\vb*{\omega} \cdot \vb*{S} \cdot \vb*{\omega} = \sum_{i=1}^{3} \lambda_{i} (\vb*{e}_{i} \cdot \vb*{\omega})^{2}$, where $\vb*{\omega}$ is the vorticity, $\vb*{S}$ is the strain-rate tensor, $\lambda_{i}$ ($\lambda_{1} \geq \lambda_{2} \geq \lambda_{3}$) are the eigenvalues of $\vb*{S}$, and $\vb*{e}_{i}$ are the corresponding unit eigenvectors.
Thus, the strength of vortex stretching is determined not only by $\abs{\vb*{\omega}}$ and $\lambda_{i}$ but also by the alignment between $\vb*{\omega}$ and $\vb*{e}_{i}$.
In Newtonian turbulence, the vorticity at each scale tends to align with the strongest stretching direction $\vb*{e}_{1}$ of the strain-rate tensor at scales several times larger \cite{hamlington_et_al_2008, Goto_et_al_2017}.
This is an important property indicating that larger-scale strain rates tend to stretch smaller-scale vortices.
In the following, for two adjacent scales, we refer to the larger one as the parent generation and the smaller one as the child generation.
We then examine how polymers change the alignment of $\vb*{\omega}$ of the child generation with $\vb*{e}_{1}$ of the strain-rate tensor of the parent generation.
For example, for the large (parent) and medium (child) scales, we examine the alignment of the pair $(\vb*{e}_{1}^{\mathrm{L}}, \vb*{\omega}^{\mathrm{M}})$.

First, we examine the pairs between adjacent generations: $(\vb*{e}_{1}^{\mathrm{L}}, \vb*{\omega}^{\mathrm{M}})$, $(\vb*{e}_{1}^{\mathrm{M}}, \vb*{\omega}^{\mathrm{S}})$, and $(\vb*{e}_{1}^{\mathrm{S}}, \vb*{\omega}^{\mathrm{VS}})$.
For each pair, we evaluate the probability density function (PDF) of $\cos \theta_{1} = \abs{\vb*{e}_{1} \cdot \vb*{\omega}} / \abs{\vb*{\omega}}$, where $\theta_{1}$ ($0 \leq \theta_{1} \leq \pi / 2$) is the angle between $\vb*{e}_{1}$ of the parent generation and $\vb*{\omega}$ of the child generation.
When the orientation of $\vb*{\omega}$ relative to $\vb*{e}_{1}$ is isotropic, this PDF is uniformly $1$.
To relate the alignment to the vortical structures shown later, we evaluate the PDF only at the points where $Q > 2\sigma_{\mathrm{Q}}$.
Here, $Q$ is the second invariant of the velocity gradient tensor at the scale of the vorticity, and $\sigma_{\mathrm{Q}}$ is its spatial standard deviation.

\begin{figure}
    \begin{center}
        \includegraphics[width=\linewidth]{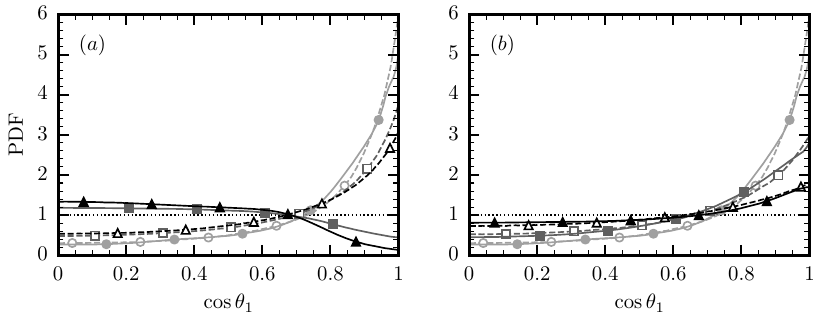}
        \caption{
            Time-averaged PDFs of $\cos \theta_{1}$.
            Here, $\theta_{1}$ is the angle between the vorticity $\vb*{\omega}$ and the eigenvector $\vb*{e}_{1}$ corresponding to the largest eigenvalue of the strain-rate tensor at a larger scale.
            ($a$)\ Alignment of $\vb*{\omega}$ of the child generation with $\vb*{e}_{1}$ of the parent generation: $(\vb*{e}_{1}^{\mathrm{L}}, \vb*{\omega}^{\mathrm{M}})$ (light-gray circles), $(\vb*{e}_{1}^{\mathrm{M}}, \vb*{\omega}^{\mathrm{S}})$ (dark-gray squares), and $(\vb*{e}_{1}^{\mathrm{S}}, \vb*{\omega}^{\mathrm{VS}})$ (black triangles).
            ($b$)\ Alignment of $\vb*{\omega}$ with $\vb*{e}_{1}^{\mathrm{L}}$ at the large scale (forcing scale): $(\vb*{e}_{1}^{\mathrm{L}}, \vb*{\omega}^{\mathrm{M}})$ (light-gray circles), $(\vb*{e}_{1}^{\mathrm{L}}, \vb*{\omega}^{\mathrm{S}})$ (dark-gray squares), and $(\vb*{e}_{1}^{\mathrm{L}}, \vb*{\omega}^{\mathrm{VS}})$ (black triangles).
            The dashed lines with open symbols and the solid lines with filled symbols show the results for the Newtonian fluid and the polymer solution, respectively.
            The dotted line indicates the value of the PDF for the isotropic orientation of $\vb*{\omega}$ relative to $\vb*{e}_{1}$.
            The PDFs are evaluated only at the points where $Q$ at the scale of the vorticity satisfies $Q > 2\sigma_{\mathrm{Q}}$.
        }
        \label{fig:alignment_cross}
    \end{center}
\end{figure}

Figure~\ref{fig:alignment_cross}($a$) shows the alignment of $\vb*{\omega}$ of the child generation with $\vb*{e}_{1}$ of the parent generation.
For the Newtonian fluid (dashed lines, open symbols), the PDFs have a peak at $\cos \theta_{1} = 1$ for all pairs, $(\vb*{e}_{1}^{\mathrm{L}}, \vb*{\omega}^{\mathrm{M}})$ (light-gray circles), $(\vb*{e}_{1}^{\mathrm{M}}, \vb*{\omega}^{\mathrm{S}})$ (dark-gray squares), and $(\vb*{e}_{1}^{\mathrm{S}}, \vb*{\omega}^{\mathrm{VS}})$ (black triangles).
This indicates that the vorticity of each generation tends to align with $\vb*{e}_{1}$ of its parent generation.
This result is consistent with the cascade picture based on the vortex stretching between generations.
For the polymer solution (solid lines, filled symbols), the PDF for $(\vb*{e}_{1}^{\mathrm{L}}, \vb*{\omega}^{\mathrm{M}})$ (light-gray circles) also keeps a sharp peak at $\cos \theta_{1} = 1$.
In contrast, for the pairs $(\vb*{e}_{1}^{\mathrm{M}}, \vb*{\omega}^{\mathrm{S}})$ (dark-gray squares) and $(\vb*{e}_{1}^{\mathrm{S}}, \vb*{\omega}^{\mathrm{VS}})$ (black triangles), this peak disappears.
Moreover, the PDFs around $\cos \theta_{1} = 1$ become smaller than $1$, i.e., the value for the isotropic orientation of $\vb*{\omega}$ relative to $\vb*{e}_{1}$ (dotted line).
This shows that $\vb*{\omega}^{\mathrm{S}}$ and $\vb*{\omega}^{\mathrm{VS}}$ become less likely to align with $\vb*{e}_{1}^{\mathrm{M}}$ and $\vb*{e}_{1}^{\mathrm{S}}$ of their parent generations, respectively.
These results indicate that, for the polymer solution, the strain rate at the large scale (i.e., the forcing scale) still stretches medium-scale vortices.
At smaller scales, however, the stretching of child-generation vortices by the parent generation is suppressed.

Figure~\ref{fig:alignment_cross}($b$) shows the alignment of $\vb*{\omega}^{\mathrm{M}}$, $\vb*{\omega}^{\mathrm{S}}$, and $\vb*{\omega}^{\mathrm{VS}}$ with $\vb*{e}_{1}^{\mathrm{L}}$ at the large (i.e., forcing) scale.
In contrast to Fig.~\ref{fig:alignment_cross}($a$), for all pairs, $(\vb*{e}_{1}^{\mathrm{L}}, \vb*{\omega}^{\mathrm{M}})$ (light-gray circles), $(\vb*{e}_{1}^{\mathrm{L}}, \vb*{\omega}^{\mathrm{S}})$ (dark-gray squares), and $(\vb*{e}_{1}^{\mathrm{L}}, \vb*{\omega}^{\mathrm{VS}})$ (black triangles), the PDFs for the polymer solution keep a peak at $\cos \theta_{1} = 1$.
These PDFs are almost identical to those for the Newtonian fluid.
Thus, even for the polymer solution, the large-scale strain rate still stretches vortices irrespective of their scale.

\begin{figure}
    \begin{center}
        \includegraphics[width=\linewidth]{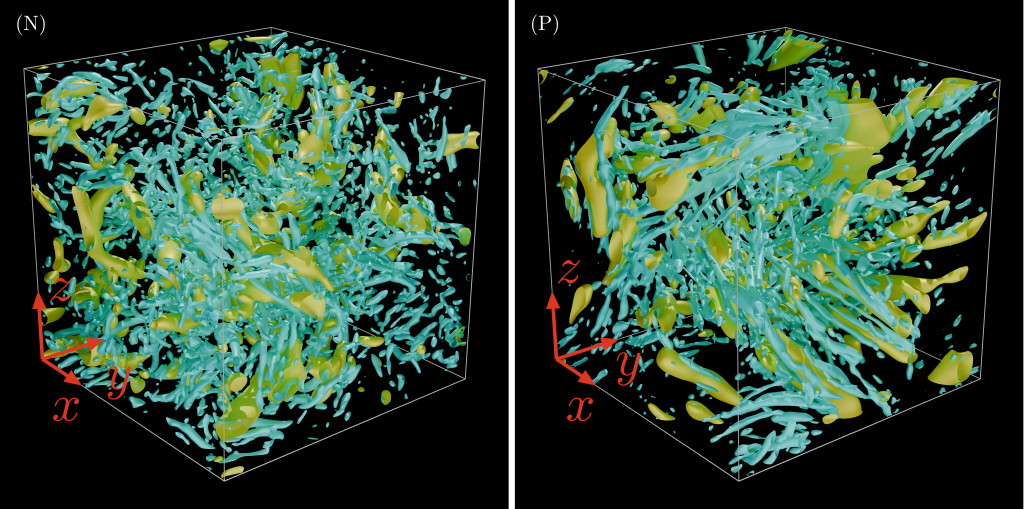}
        \caption{
            Positive isosurfaces of $Q^{\mathrm{M}}$ (yellow) and $Q^{\mathrm{S}}$ (cyan) for ($\mathrm{N}$)\ the Newtonian fluid ($t / \tauL = 0$) and ($\mathrm{P}$)\ the polymer solution ($t / \tauL \approx 10$).
            The superscripts $\mathrm{M}$ and $\mathrm{S}$ denote the medium and small scales, respectively.
            The threshold is $Q = 2\sigma_{\mathrm{Q}}$, where $\sigma_{\mathrm{Q}}$ is the spatial standard deviation of $Q$ at each scale.
        }
        \label{fig:visualization}

        \vspace{12pt}
        \includegraphics[width=0.94\linewidth]{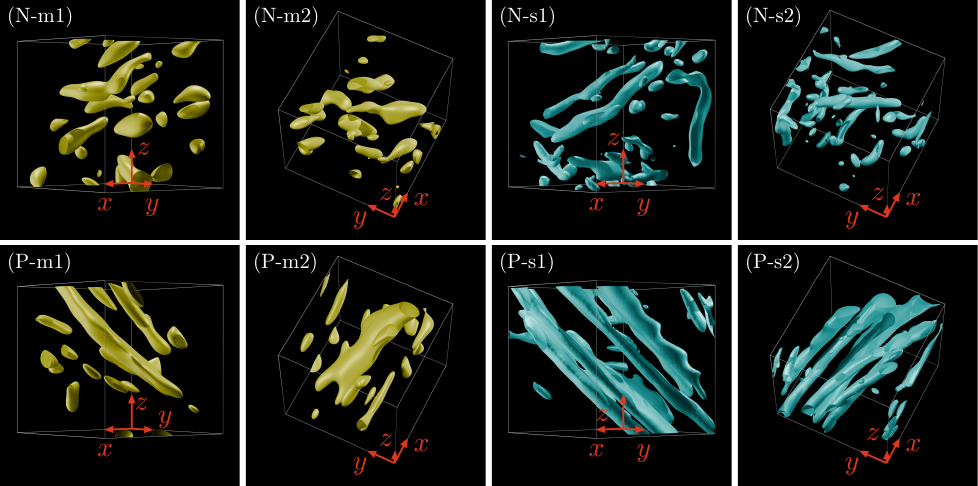}
        \caption{
            Magnified views of the isosurfaces of $Q$ in a part of Fig.~\ref{fig:visualization} for ($\mathrm{N}$)\ the Newtonian fluid ($t / \tauL = 0$) and ($\mathrm{P}$)\ the polymer solution ($t / \tauL \approx 10$).
            The threshold is $Q = 2\sigma_{\mathrm{Q}}$.
            Panels ($\mathrm{m}1, \mathrm{m}2$) show the medium scale ($3 \leq \abs{\vb*{k}} < 9$) and panels ($\mathrm{s}1, \mathrm{s}2$) show the small scale ($9 \leq \abs{\vb*{k}} < 27$).
            The numbers $1$ and $2$ denote different viewing directions of the same region.
            The magnified regions are cubes with side lengths $\pi$ for the medium scale and $\pi / 2$ for the small scale, and the latter region is located inside the former.
            The same regions are shown for the Newtonian fluid and the polymer solution.
            The colors are the same as in Fig.~\ref{fig:visualization}.
        }
        \label{fig:visualization_zoom}
    \end{center}
\end{figure}

\textit{Modulation of coherent structures}---To examine how the change in the alignment shown in Fig.~\ref{fig:alignment_cross}($a$) appears in vortical structures, we visualize those at the medium and small scales.
We identify vortical structures by positive isosurfaces of $Q$ at each scale and set the threshold to $Q = 2\sigma_{\mathrm{Q}}$, as for the PDFs in Fig.~\ref{fig:alignment_cross}.
Figure~\ref{fig:visualization} shows the isosurfaces of $Q^{\mathrm{M}}$ (yellow) and $Q^{\mathrm{S}}$ (cyan) for ($\mathrm{N}$)\ the Newtonian fluid ($t / \tauL = 0$) and ($\mathrm{P}$)\ the polymer solution ($t / \tauL \approx 10$).
For the Newtonian fluid [Fig.~\ref{fig:visualization}($\mathrm{N}$)], short vortex tubes seem oriented in various directions at both scales.
In contrast, for the polymer solution [Fig.~\ref{fig:visualization}($\mathrm{P}$)], vortex tubes are elongated and appear to be oriented in the same direction over wider regions.

To examine these structures in detail, we show in Fig.~\ref{fig:visualization_zoom} magnified views of a part of the computational domain.
For the Newtonian fluid, most vortex tubes are short at both scales, and no global alignment is observed, although some of them are locally parallel to each other [Fig.~\ref{fig:visualization_zoom}($\mathrm{N}$)].
In contrast, for the polymer solution, vortex tubes at both scales are more elongated than those for the Newtonian fluid and almost parallel to each other.
This alignment extends over a wide region comparable in size to the integral length ($\approx 1.5$) of the Newtonian turbulence, as seen in the magnified regions with side lengths $\pi$ and $\pi/2$ [Fig.~\ref{fig:visualization_zoom}($\mathrm{P}$)].
Furthermore, the medium- and small-scale vortex tubes are aligned in almost the same direction.
We have confirmed similar structures in regions other than those shown in the figure.
These structures are consistent with the results in Fig.~\ref{fig:alignment_cross}.
That is, the stretching of small-scale vortices by the medium scale is suppressed [Fig.~\ref{fig:alignment_cross}($a$)].
In contrast, the large-scale strain rate (not visualized here) still stretches both medium- and small-scale vortices [Fig.~\ref{fig:alignment_cross}($b$)].
This explains why the vortex tubes at both scales are almost parallel to each other.

\textit{Quasi-two-dimensionalization at small scales}---Finally, we demonstrate that the medium- and small-scale strain rates are less likely to stretch vortices of their child generations.
We also show that the flow at these scales is quasi-two-dimensional.
Specifically, we first examine the intermediate eigenvalue $\lambda_{2}$ of the strain-rate tensor of the parent generation.
We then examine the alignment between the corresponding eigenvector $\vb*{e}_{2}$ and $\vb*{\omega}$ of the child generation.

\begin{figure}
    \begin{center}
        \includegraphics[width=\linewidth]{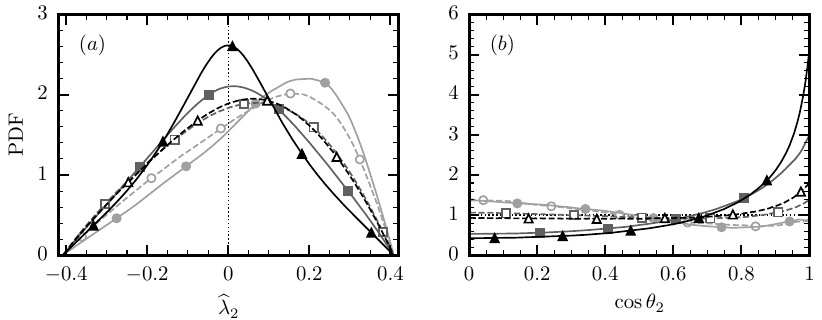}
        \caption{
            Time-averaged PDFs of ($a$)\ the normalized intermediate eigenvalue $\widehat{\lambda}_{2}$ and ($b$)\ $\cos \theta_{2}$, where $\theta_{2}$ is the angle between $\vb*{e}_{2}$ of the parent generation and $\vb*{\omega}$ of the child generation.
            In ($a$), the symbols indicate the scale of the parent generation: large (light-gray circles), medium (dark-gray squares), and small (black triangles).
            In ($b$), they indicate the pairs with these parent generations in the same order: $(\vb*{e}_{2}^{\mathrm{L}}, \vb*{\omega}^{\mathrm{M}})$, $(\vb*{e}_{2}^{\mathrm{M}}, \vb*{\omega}^{\mathrm{S}})$, and $(\vb*{e}_{2}^{\mathrm{S}}, \vb*{\omega}^{\mathrm{VS}})$.
            The dashed lines with open symbols and the solid lines with filled symbols show the results for the Newtonian fluid and the polymer solution, respectively.
            The dotted lines indicate $\widehat{\lambda}_{2} = 0$, i.e., the value in a two-dimensional flow, in ($a$) and the value of the PDF for the isotropic orientation of $\vb*{\omega}$ relative to $\vb*{e}_{2}$ in ($b$).
            The PDFs in ($b$) are evaluated only at the points where $Q$ at the scale of the vorticity satisfies $Q > 2\sigma_{\mathrm{Q}}$.
        }
        \label{fig:quasi_2d}
    \end{center}
\end{figure}

Recall that in a two-dimensional flow, vortex stretching does not occur, because $\lambda_{2}$ is $0$ and $\vb*{\omega}$ is parallel to $\vb*{e}_{2}$.
Figure~\ref{fig:quasi_2d}($a$) shows the PDFs of the normalized intermediate eigenvalue $\widehat{\lambda}_{2}$ of the strain-rate tensor at the large, medium, and small scales.
Here, we define $\widehat{\lambda}_{2} = \lambda_{2} / \sqrt{\lambda_{1}^{2} + \lambda_{2}^{2} + \lambda_{3}^{2}}$.
For the Newtonian fluid (dashed lines, open symbols), the PDFs are biased toward positive values irrespective of the scale.
For the polymer solution (solid lines, filled symbols), the PDF of $\widehat{\lambda}_{2}^{\mathrm{L}}$ at the large scale (light-gray circles) also remains biased toward positive values.
In contrast, for $\widehat{\lambda}_{2}^{\mathrm{M}}$ at the medium scale (dark-gray squares) and $\widehat{\lambda}_{2}^{\mathrm{S}}$ at the small scale (black triangles), the peak of the PDF shifts to $\widehat{\lambda}_{2} \approx 0$.
This change is more significant at the small scale.
We have confirmed that the peaks at both scales are higher than that for an isotropic Gaussian random velocity gradient (not shown), whose PDF also has a peak at $\widehat{\lambda}_{2} = 0$.
These results show that the strain-rate tensors at these scales have a two-dimensional feature: on average, they cause neither stretching nor compression in the $\vb*{e}_{2}$ direction.

Next, we show in Fig.~\ref{fig:quasi_2d}($b$) the PDFs of $\cos \theta_{2}$, where $\theta_{2}$ is the angle between $\vb*{e}_{2}$ of the parent generation and $\vb*{\omega}$ of the child generation.
For the Newtonian fluid, the PDFs for the vorticity at the small and very small scales have a weak peak at $\cos \theta_{2} = 1$, but this peak is lower than that of $\cos \theta_{1}$ shown in Fig.~\ref{fig:alignment_cross}($a$).
For the polymer solution, the PDF for $(\vb*{e}_{2}^{\mathrm{L}}, \vb*{\omega}^{\mathrm{M}})$ (light-gray circles) is almost identical to that for the Newtonian fluid.
In contrast, the PDFs for $(\vb*{e}_{2}^{\mathrm{M}}, \vb*{\omega}^{\mathrm{S}})$ (dark-gray squares) and $(\vb*{e}_{2}^{\mathrm{S}}, \vb*{\omega}^{\mathrm{VS}})$ (black triangles) show a higher peak at $\cos \theta_{2} = 1$ than those for the Newtonian fluid.
Thus, $\vb*{\omega}^{\mathrm{S}}$ and $\vb*{\omega}^{\mathrm{VS}}$ tend to align with $\vb*{e}_{2}$ of their parent generations instead of $\vb*{e}_{1}$.
However, the strain rate of the parent generation hardly stretches $\vb*{\omega}^{\mathrm{S}}$ and $\vb*{\omega}^{\mathrm{VS}}$ in the $\vb*{e}_{2}$ direction [Fig.~\ref{fig:quasi_2d}($a$)].
Therefore, for the polymer solution, the flow at scales smaller than the forcing scale becomes quasi-two-dimensional and does not cause vortex stretching at even smaller scales.
In contrast, the strain rate at the large scale (i.e., the forcing scale) still stretches vortices [Fig.~\ref{fig:alignment_cross}($b$)].
Consequently, vortices at all scales smaller than the forcing scale are stretched mainly by the large-scale strain rate and are therefore parallel to each other.
This is consistent with the results shown in Figs.~\ref{fig:visualization} and \ref{fig:visualization_zoom} that the medium- and small-scale vortex tubes are almost parallel to each other.

\textit{Summary}---In the present study, we have applied scale decomposition to the velocity field obtained by direct numerical simulations of turbulence in dilute polymer solutions.
We have examined how polymers modulate the energy cascade picture, focusing on the alignment between vorticity and strain rate of different generations.
We have demonstrated that polymers suppress vortex stretching by parent generations smaller than the forcing scale.
Moreover, the flow at these scales becomes quasi-two-dimensional.

In Newtonian turbulence, the vorticity of each generation aligns with the strongest stretching direction of its parent generation.
For turbulence in dilute polymer solutions, this alignment is maintained between the forcing scale and its child generation [Fig.~\ref{fig:alignment_cross}($a$)].
In subsequent generations, however, the vorticity becomes less likely to align with the strongest stretching direction of its parent generation.
Instead, it aligns with the direction in which almost no stretching or compression occurs on average [Figs.~\ref{fig:alignment_cross}($a$) and \ref{fig:quasi_2d}].
Meanwhile, it still aligns with the strongest stretching direction at the forcing scale, as in Newtonian turbulence [Fig.~\ref{fig:alignment_cross}($b$)].
Correspondingly, vortex tubes at different scales are elongated and parallel to each other over regions comparable in size to the integral length (Figs.~\ref{fig:visualization} and \ref{fig:visualization_zoom}).
Thus, vortices at the forcing scale stretch those of the next generation, but this stretching is not repeated in subsequent generations.

Therefore, polymer addition substantially changes the vorticity--strain alignment at each scale.
We propose that this change affects the energy cascade and leads to the modulation of the turbulence statistics shown in Fig.~\ref{fig:energy_spectrum}.
Although the present simulation captures only a few generations of vortices, we expect a similar modulation of the cascade at higher Reynolds numbers, provided that the Deborah number is sufficiently large.

\begin{acknowledgments}
\sloppy  %
This study was supported by the JSPS Grant-in-Aid for JSPS Fellows (JP24KJ1627), Scientific Research (25K01158 and 26K17306), and Transformative Research Areas (JP26H00389).
The numerical simulations were conducted using computational resources of Fugaku provided by the RIKEN Center for Computational Science (hp260139) and Plasma Simulator Sousei provided under the auspices of the NIFS Collaboration Research Program (NIFS26KISC034).
\end{acknowledgments}

\section*{Author Declarations}
\subsection*{Conflict of Interest}
The authors have no conflicts to disclose.

\subsection*{Author Contributions}
\textbf{Hayato Masuda:} Conceptualization (equal); Data curation (lead); Formal analysis (lead); Funding acquisition (supporting); Investigation (lead); Methodology (equal); Software (lead); Validation (lead); Visualization (lead); Writing -- original draft (lead); Writing -- review \& editing (equal).
\textbf{Yusuke Koide:} Conceptualization (equal); Methodology (equal); Supervision (supporting); Writing -- review \& editing (equal).
\textbf{Yutaro Motoori:} Conceptualization (equal); Methodology (equal); Supervision (supporting); Writing -- review \& editing (equal).
\textbf{Susumu Goto:} Conceptualization (equal); Funding acquisition (lead); Methodology (equal); Resources (lead); Supervision (lead); Writing -- review \& editing (equal).

\section*{Data Availability}
The data that support the findings of this study are available from the corresponding author upon reasonable request.

\bibliography{refs}

\end{document}